\documentclass[a4paper,UKenglish,cleveref, autoref, thm-restate, pdfa]{lipics-v2021}

\pdfoutput=1 
\hideLIPIcs  

\newcommand{\stepparagraph}[1]{%
  \par\medskip\noindent\textbf{#1}\quad\ignorespaces}

\newcommand{\AlgInput}{\item[\textbf{Input:}]}
\newcommand{\AlgOutput}{\item[\textbf{Output:}]}

\usepackage{algorithm}
\usepackage[noend]{algpseudocode}
\usepackage{tikz}
\usepackage{mathtools}
\usepackage{dsfont}

\title{Exploring One Chain at a Time: A Structural Approach to Optimal Temporal Graph Exploration} 

\titlerunning{A Structural Approach to Optimal Temporal Graph Exploration}

\author{Thomas {Erlebach}}{Durham University, Department of Computer Science, Durham, United Kingdom \and \url{https://www.durham.ac.uk/staff/thomas-erlebach/}}{thomas.erlebach@durham.ac.uk}{https://orcid.org/0000-0002-4470-5868} {}

\author{Edina {Marica}}{Technical University of Munich, Campus Straubing for Biotechnology and Sustainability, Professorship of Optimization and Sustainable Decision Making, Straubing, Germany \and \url{https://odm.cs.tum.de/en/}}{edina.marica@tum.de}{https://orcid.org/0009-0003-0594-000X}{}

\author{Clemens {Thielen}}{Technical University of Munich, Campus Straubing for Biotechnology and Sustainability, Professorship of Optimization and Sustainable Decision Making, Straubing, Germany \and \url{https://odm.cs.tum.de/en/}}{clemens.thielen@tum.de}{https://orcid.org/0000-0003-0897-3571}{}

\authorrunning{T. Erlebach, E. Marica, and C. Thielen} 



\acknowledgements{We used ChatGPT (OpenAI) to assist with proof writing, consistency checks, literature research, and language editing. The algorithmic ideas and mathematical results are our own. We reviewed and revised the AI-assisted formulations and take full responsibility for the content of this paper.}

\nolinenumbers

\begin{document}

\maketitle

\begin{abstract}
Temporal graphs are graphs whose edge availability changes over time. We consider simple, undirected temporal graphs with finite lifetime and unit edge traversal times. The Temporal Exploration Problem (TEXP) asks for an optimal exploration, that is, a journey that starts at a given source vertex and minimizes the time by which all vertices have been visited. If no such journey exists, the problem requires correctly deciding that the temporal graph is not explorable. Deciding whether a temporal graph admits an exploration is NP-complete. This motivates the study of structural properties of the underlying graph (the static graph formed by the union of all available edges) that allow for polynomial-time solvability of the TEXP.

Aaron et al.~\cite{Aaron2014} conjectured that the maximal class of underlying graphs admitting polynomial-time solvability consists of graphs with polynomially many spanning trees, each having at most logarithmically many leaves.

By exploiting structural properties of optimal explorations, we present an algorithm for the TEXP with runtime $p\cdot 2^{O(b+\beta)}\cdot T\cdot n^{O(1)}$, where $n$ is the number of vertices and $T$ is the lifetime. The three structural parameters~$b$, $\beta$, and~$p$ capture, respectively, the size of the set consisting of the source vertex and all vertices of degree other than two, the number of chains of length at least two delimited by these vertices, and the number of sets of edges of such chains whose removal preserves connectivity of the underlying graph.

We show that $\beta\leq b-1+\log(p)$ and, hence, obtain polynomial-time solvability of the TEXP for families of underlying graphs with $p=n^{O(1)}$ and $b=O(\log(n))$ uniformly over all graphs in the family and all choices of the source vertex. The conditions conjectured by Aaron et al.~\cite{Aaron2014} imply these bounds and are, thus, sufficient for polynomial-time solvability. Moreover, we present a family of underlying graphs with superpolynomially many spanning trees for which the TEXP is nevertheless polynomial-time solvable by our algorithm, thereby disproving the maximality claim of their conjecture.
\end{abstract}

\section{Introduction}

A fundamental question in algorithmic graph theory is how quickly an agent starting at a given source vertex can visit all vertices of a graph. We study this question for simple undirected temporal graphs with finite lifetime~$T$, given by a sequence of graphs~$G_0,\ldots,G_{T-1}$ on a common set of~$n$ vertices. Each~$G_t$ contains precisely the edges available at time step~$t$. The \emph{underlying graph}~$G$ is the union of these graphs.

At each time step~$t$, an agent may wait at the current vertex or traverse an incident edge of~$G_t$, arriving at the other endpoint at time~$t+1$. An \emph{exploration} is a journey that starts at a given source vertex~$s$ and visits all vertices by time~$T$. The source vertex~$s$ is considered visited at time zero. The \emph{arrival time} of an exploration is the time at which it reaches the last unvisited vertex. We study the Temporal Exploration Problem (TEXP), adapted from Michail and Spirakis~\cite{MichailSpirakis2016}. The task is to find an \emph{optimal exploration}, that is, one with earliest arrival time, or to determine that no exploration exists.

The TEXP is polynomial-time solvable when~$G$ is a path, whereas even deciding whether an exploration exists is NP-complete when~$G$ is a star~\cite{Aaron2014}. For~$n\geq 3$, both graphs have a unique spanning tree, with two and~$n-1$ leaves, respectively. Aaron et al.~\cite{Aaron2014} conjectured that the largest class of underlying graphs for which the TEXP is polynomial-time solvable consists of graphs with polynomially many spanning trees, each having~$O(\log(n))$ leaves. We prove that these conditions are sufficient. In fact, our algorithm solves the TEXP in polynomial time for a strictly larger class of underlying graphs, thereby disproving the maximality claim.

We may assume that~$G$ is connected, since otherwise no exploration exists. Let~$B$ consist of the source vertex~$s$ and all vertices of~$G$ of degree other than two, and let~$b\coloneqq |B|$. Whenever a walk enters a vertex outside~$B$, there is exactly one edge along which it can continue without turning around. Thus, the edges of~$G$ decompose uniquely, up to reversal, into \emph{$B$-chains}, that is, walks of positive length with pairwise distinct edges, both endpoints in~$B$, and all internal vertices outside~$B$. We call a $B$-chain \emph{nontrivial} if it has an internal vertex and denote the number of such chains by~$\beta$.

An exploration may enter a nontrivial $B$-chain from both ends and leave one edge untraversed. Omitting two edges of the same chain would make some internal vertices unreachable from~$s$. More generally, deleting all edges omitted by an exploration must leave~$G$ connected. We call a set~$P$ of edges of nontrivial $B$-chains a \emph{feasible omitted pattern} if~$G-P$ is connected. The number~$p$ of such patterns depends only on~$G$ and~$s$.

For each feasible omitted pattern~$P$, we delete the edges in~$P$, splitting the affected chains. We show that, whenever an exploration exists, there is a choice of~$P$ for which an optimal exploration consists entirely of complete traversals of the resulting chains without turning around at internal vertices. To check whether all vertices have been visited, it then suffices to track the chain endpoints visited and the nontrivial chains traversed. For each~$P$, we encode this information in an auxiliary directed temporal graph and compute earliest-arrival temporal paths using the algorithm of Wu et al.~\cite{Wu2016}.

Our algorithm solves the TEXP in $p\cdot 2^{O(b+\beta)}\cdot T\cdot n^{O(1)}$ time. We further show that~$\beta\leq b-1+\log(p)$. Thus, the TEXP is polynomial-time solvable for families of underlying graphs in which~$p=n^{O(1)}$ and~$b=O(\log(n))$ hold uniformly over all graphs in the family and all choices of the source vertex.

We show that the conditions conjectured by Aaron et al.~\cite{Aaron2014} imply these bounds on~$p$ and~$b$ and are, thus, sufficient for polynomial-time solvability of the TEXP. To disprove the converse, we exhibit a family of underlying graphs with superpolynomially many spanning trees, each having~$O(\log(n))$ leaves. Since~$b=O(\log(n))$ and~$p=1$ hold uniformly over all graphs in this family and all choices of the source vertex, our algorithm nevertheless solves the TEXP in polynomial time on this family.

After reviewing related work and introducing the necessary terminology, we establish structural properties of optimal explorations. We then present our algorithm, prove its correctness, analyze its runtime, and derive sufficient conditions for polynomial-time solvability.

\subsection{Related Work}

We review results on the computational complexity of the TEXP, with an emphasis on the role of the underlying graph. For a broader overview of temporal exploration and its variants, we refer the reader to Erlebach and Spooner~\cite[Section~1.2]{ErlebachSpooner2023}.

Michail and Spirakis~\cite{MichailSpirakis2016} studied the TEXP in the context of traveling salesman problems on temporal graphs. They proved that deciding whether an exploration exists is NP-complete even for undirected temporal graphs. They also established inapproximability results for directed temporal graphs. Bodlaender and van der Zanden~\cite{BodlaenderZanden2019} showed that the decision problem remains NP-complete even when the underlying graph has pathwidth two and each~$G_t$ is a tree.

Erlebach et al.~\cite{Erlebach2021} considered the case in which each~$G_t$ is connected and~$T\geq n^2$, so an exploration always exists. They showed that computing an optimal exploration is NP-hard even when the underlying graph is planar with maximum degree three and every edge is available at every time step. They also proved that approximating the TEXP within a factor of~$O(n^{1-\varepsilon})$ is NP-hard for every constant~$\varepsilon>0$. For temporal graphs that are connected at every time step, Yamamoto~\cite{Yamamoto2026} strengthened this result by ruling out a polynomial-time $(\alpha n)$-approximation algorithm for some constant~$\alpha>0$ unless~$\mathrm{P}=\mathrm{NP}$.

Erlebach and Spooner~\cite{ErlebachSpooner2023} gave a dynamic programming algorithm for finding an earliest-arrival temporal walk that starts at a given source vertex and visits a prescribed set of~$k$ vertices. Its runtime is~$O(2^k\cdot k\cdot T\cdot n^2)$. Setting~$k=n$ yields an $O(2^n\cdot T\cdot n^3)$-time algorithm for the TEXP.

Aaron et al.~\cite{Aaron2014} studied the Dynamic Map Visitation Problem (DMVP) under various assumptions on edge availability. For a single agent, their model with recurrent edges corresponds to ours over a finite time horizon, as discussed in the preliminaries. In addition to the results for paths and stars mentioned above, they proved NP-completeness of the decision problem for trees of maximum degree three and gave a polynomial-time algorithm for cycles. Their algorithm for general underlying graphs has runtime~$O(T\cdot n^3+n^2\cdot 2^n)$.

For any fixed~$c$, they also established polynomial-time solvability for $O(\log(n))$-leaf $c$-almost-trees, that is, connected graphs with~$O(\log(n))$ vertices of degree one and~$n-1+c$ edges. Their algorithm for this class enumerates candidates for the edge-induced subgraph of an optimal exploration.

Our algorithm builds on the observation of Aaron et al.~\cite{Aaron2014} that, whenever an exploration exists, some optimal exploration never turns around at a vertex of degree two in its edge-induced subgraph. For each feasible omitted pattern, we compute earliest-arrival temporal paths in an auxiliary graph whose temporal edges represent chain traversals. Each such path implicitly determines which single-edge $B$-chains are traversed.

\section{Preliminaries}

This section introduces the necessary definitions and terminology. Throughout this paper, $\log$ denotes the logarithm to base~$2$. We define temporal graphs similarly to~\cite{Aaron2014}.
\begin{definition}[Temporal graph]\label{def:temporal_graph}
    A simple, undirected (discrete-time) \emph{temporal graph} is a five-tuple $\mathcal{G} = (V,E,T,\rho,\zeta)$, where~$V$ is a finite set of vertices, $E\subseteq\{\{u,v\}:u,v\in V,\ u\neq v\}$ is a finite set of edges, $T \in \mathbb{N}_{>0}$ is the \emph{lifetime} of the temporal graph, $\rho:E\times\{0,\ldots,T-1\}\rightarrow\{0,1\}$ is a \emph{presence function} with~$\rho(e,t) = 1$ if and only if edge~$e \in E$ is available at time step~$t \in \{0,\dots, T-1\}$, and~$\zeta:E\times\{0,\ldots,T-1\}\rightarrow\mathbb{N}_{>0}$ is a \emph{latency function} that gives the time it takes to traverse edge~$e$ if starting at time step~$t$. We require every edge in~$E$ to be available at least once during the lifetime of~$\mathcal G$. 
    The graph~$G =(V,E)$ is called the \emph{underlying graph} of~$\mathcal{G}$, and we write~$n\coloneqq|V|$ and~$m\coloneqq|E|$.
\end{definition}

\noindent
In this paper,~$\zeta(e,t) = 1$ for all edges~$e\in E$ and all time steps~$t\in \{0,\dots, T-1\}$. Hence, in the following, we represent a temporal graph by the quadruple $\mathcal{G} = (V,E,T,\rho)$.

\begin{definition}[Walk]\label{def:walk}
    Let~$G=(V,E)$ be a simple undirected graph. For an integer~$k\geq 0$, a \emph{walk} of \emph{length}~$k$ in~$G$ is a sequence~$W=(v_0,\ldots,v_k)$ of vertices in~$V$ such that~$\{v_{i-1},v_i\}\in E$ for every~$i\in\{1,\ldots,k\}$. We call~$v_0$ and~$v_k$ the \emph{endpoints} of~$W$ and~$v_1,\ldots,v_{k-1}$ its \emph{internal vertices}. A walk is called \emph{closed} if~$v_0=v_k$. We denote by~$E(W)$ the set of edges traversed by~$W$.
\end{definition}

\begin{definition}[Journey]
    A \emph{journey} in~$\mathcal{G} = (V,E,T,\rho)$ is a sequence $J=((v_{i-1},v_i,t_i))_{i=1}^k$, where $(v_0,\ldots,v_k)$ is a walk in~$G=(V,E)$, $t_i\in\{0,\dots,T-1\}$ with $\rho(\{v_{i-1},v_i\},t_i)=1$ for all $i\in\{1,\ldots,k\}$, and $t_{i+1}\geq t_i+1$ for all $i\in\{1,\ldots,k-1\}$. We say that~$J$ starts at~$v_0$ and ends at~$v_k$, and we call~$v_k$ the \emph{final vertex} of~$J$. A journey may \emph{wait} at a vertex, that is, remain there for one or more time steps. Waiting is allowed both before the first edge traversal and between consecutive edge traversals.
\end{definition}

\begin{definition}[Exploration]
    For a given temporal graph $\mathcal{G}=(V,E,T,\rho)$ and a source vertex~$s\in V$, an \emph{exploration of~$\mathcal{G}$ (starting at~$s)$} is a journey that starts at~$s$ and visits all vertices of~$\mathcal{G}$. 
    We call~$\mathcal{G}$ \emph{explorable} if it has at least one exploration (starting at $s$).
    The \emph{edge-induced subgraph}~$G^J$ of an exploration~$J$ is the subgraph of~$G$ induced by the edges traversed by~$J$.
\end{definition}

Since the source vertex~$s$ is given as part of the input, we consider it fixed and, in what follows, refer to explorations of $\mathcal{G}$ starting at~$s$ simply as explorations of~$\mathcal{G}$.

\begin{definition}[Optimal exploration]
    For a given explorable temporal graph $\mathcal{G}=(V,E,T,\rho)$ with source vertex~$s\in V$, the arrival time of an exploration~$J$ of~$\mathcal{G}$ is the time step at which the exploration reaches the last unvisited vertex of~$\mathcal{G}$. An exploration with earliest arrival time is called an \emph{optimal exploration} of~$\mathcal{G}$.  
\end{definition}

We adapt the formulation of the Temporal Exploration Problem used by Michail and Spirakis~\cite{MichailSpirakis2016} to our setting.
\begin{definition}[Temporal Exploration Problem (TEXP)]\label{def:problem}
    Given a temporal graph $\mathcal{G}=(V,E,T,\rho)$ and a source vertex~$s \in V$, the Temporal Exploration Problem (TEXP) asks to either return an optimal exploration of~$\mathcal{G}$ or to correctly decide that~$\mathcal{G}$ is not explorable.
\end{definition}

Throughout this paper, we consider only explorations that terminate immediately upon visiting the last previously unvisited vertex of~$\mathcal{G}$. This is without loss of generality for TEXP, since removing any subsequent traversals does not change the arrival time of the exploration.
Additionally, we assume that~$\mathcal{G}$ is a temporal graph with connected underlying graph~$G$. A temporal graph with a disconnected underlying graph is not explorable, and connectivity can be checked in $O(n^2T)$ time by constructing~$G$ and running BFS or DFS on it. We also assume that~$G$ has at least two vertices, since the case~$|V|=1$ is trivial.

Note that, in~\cite{Aaron2014}, the authors study the Dynamic Map Visitation Problem (DMVP) on multiple classes of temporal graphs. However, they formulate the conjecture addressed in this paper on the class~$\mathcal{R}$ of temporal graphs with recurrent edges. In this class, the underlying graph is connected, and for every edge~$e\in E$ and every time step~$t$, there exists a time step~$t'>t$ such that $\rho(e,t')=1$. They take as input for the DMVP a finite temporal graph which is a subgraph of an infinite temporal graph satisfying this recurrence property. Hence, the TEXP from Definition~\ref{def:problem} corresponds to the single-agent DMVP from~\cite{Aaron2014}. However, we use the terminology based on explorations, as it is more commonly used in the literature.

We represent the temporal graph~$\mathcal{G}$ explicitly by providing the graph available at each time step~$t\in\{0,\ldots,T-1\}$ by its adjacency matrix. Hence, the lifetime~$T$ is bounded by the size of the input. 
We note that Aaron et al.~\cite{Aaron2014} consider the more compact representation consisting of a sequence of graphs~$H_i$ on the same vertex set~$V$ for~$i \in \{0,\dots,\eta\}$, each represented as an adjacency matrix, with an associated integer duration~$t_i$, that is, $\mathcal{G} = ((H_0,t_0),(H_1,t_1),\ldots,(H_\eta,t_\eta))$, where, for every~$i\in\{0,\ldots,\eta\}$, the graph~$H_i$ is available at the~$t_i$ consecutive time steps~$t$ satisfying~$\sum_{j=0}^{i-1}t_j\leq t<\sum_{j=0}^{i}t_j$. 
The lifetime is~$T = \sum_{i=0}^{\eta} t_i$. In this representation, $T$ may be exponential in the input size. However, they show that, for the purpose of computing an optimal exploration, each duration~$t_i$ can be replaced by~$\min\{t_i,2n-3\}$, and an optimal exploration of the original temporal graph can be recovered by reinserting the skipped time steps as waiting time. Hence, even under this compact representation, we may assume that the lifetime is polynomially bounded in the input size.

\section{Solving the Temporal Exploration Problem (TEXP)}

In the following, we assume a temporal graph $\mathcal{G}=(V,E,T,\rho)$ with underlying graph~$G$ and a fixed source vertex~$s\in V$ to be given. The following definitions and parameters will play a key role in our solution algorithm.

\begin{definition}\label{def:b}
    Let~$B\coloneqq \{v\in V:\deg_G(v)\neq2\}\cup\{s\}$, with~$b\coloneq|B|\geq 1$, be the subset of vertices of~$G$ containing the source vertex~$s$ and all vertices of~$G$ that have degree other than two.
    A \emph{$B$-chain} is a walk of positive length in~$G$ with pairwise distinct edges, both endpoints in~$B$, and all internal vertices outside~$B$. We identify each such walk with its reversal.
\end{definition}

Note that $B$-chains are undirected by definition. Every internal vertex of a $B$-chain has degree two in~$G$ and, since the edges of a $B$-chain are pairwise distinct, can occur only once in the chain. The edges of~$G$ uniquely decompose into $B$-chains, and distinct $B$-chains have disjoint sets of internal vertices.
A $B$-chain may also be closed, with the same vertex at both ends. A single edge between two vertices of~$B$ also forms a $B$-chain.

\begin{definition}\label{def:beta}
    A $B$-chain is called \emph{nontrivial} if it contains at least one internal vertex. Let $\mathcal B\coloneqq\{\pi_1,\ldots,\pi_\beta\}$ be the set of nontrivial $B$-chains of~$G$, where $\beta\coloneqq|\mathcal B|$, and let $E(\mathcal B)\coloneqq\bigcup_{\pi\in\mathcal B}E(\pi)$. The edges of $B$-chains and nontrivial $B$-chains are called \emph{chain edges} and \emph{nontrivial chain edges}, respectively.
\end{definition}

Our approach to solving the TEXP is based on distinguishing explorations according to the sets of nontrivial chain edges they omit. To this end, we introduce the following notion of feasibility with respect to the underlying graph.

\begin{definition}\label{def:p}
A subset $P\subseteq E(\mathcal B)$ is called an \emph{omitted pattern}.
An omitted pattern~$P$ is called \emph{feasible} if $G-P$ is connected (which implies that $P$ contains at most one edge from each nontrivial $B$-chain). We denote the set of all feasible omitted patterns by
\begin{align*}
 \mathcal P
 &\coloneqq
 \left\{P\subseteq E(\mathcal B):
 G-P\text{ is connected}\right\}\\
 &=
 \left\{P\subseteq E(\mathcal B):
 |P\cap E(\pi)|\le 1\text{ for all }\pi\in\mathcal B,
 \quad G-P\text{ is connected}\right\}
\end{align*}
and let $p\coloneqq|\mathcal P|$.
For a journey~$J$, let~$E(J)$ denote the set of edges traversed by~$J$. We call $P(J)\coloneqq E(\mathcal B)\setminus E(J)$ the \emph{omitted pattern of~$J$}.
\end{definition}

Since the underlying graph $G$ is assumed to be connected, we have $\emptyset\in\mathcal P$ and, hence, $p\ge 1$. Using Definitions~\ref{def:b},~\ref{def:beta}, and~\ref{def:p}, we can now state the main results of this paper.

\begin{restatable}{theorem}{mainthm}\label{thm:chain_cut}
    Given a temporal graph $\mathcal{G} = (V,E,T,\rho)$ with underlying graph~$G$ and a source vertex~$s\in V$, the Temporal Exploration Problem can be solved in $p\cdot 2^{O(b+\beta)}\cdot T\cdot n^{O(1)}$ time, where $n=|V|$, $b=|B| = |\{v\in V: \deg_G(v)\neq 2\}\cup \{s\}|$, $\beta$ is the number of nontrivial $B$-chains of~$G$, and~$p=|\mathcal{P}|$ is the number of feasible omitted patterns of~$G$.
\end{restatable}

The following consequence of Theorem~\ref{thm:chain_cut} establishes polynomial-time solvability of the TEXP for the class of underlying graphs conjectured to be the largest such class in~\cite{Aaron2014}. As we show in Section~\ref{sec:sufficient_conditions}, however, Theorem~\ref{thm:chain_cut} actually yields polynomial-time solvability for a strictly larger class of underlying graphs.

\begin{restatable}{proposition}{mainprop}\label{prop:sp_trees_poly}
    Let~$\mathcal C$ be a family of connected graphs.
    Suppose that there exist constants $c_1,c_2,c_3>0$, depending only on~$\mathcal C$, such that, for every $n$-vertex graph $G\in\mathcal C$, $G$ has at most $c_1\cdot n^{c_2}$ spanning trees and every spanning tree of~$G$ has at most $c_3\cdot\log(n)$ leaves.
    Then, the Temporal Exploration Problem is polynomial-time solvable for temporal graphs whose underlying graphs belong to~$\mathcal C$.
\end{restatable}

In the next section, we introduce additional definitions and establish structural results that form the basis for the algorithm presented in Section~\ref{sec:algo}, where we also prove Theorem~\ref{thm:chain_cut}. In Section~\ref{sec:sufficient_conditions}, we prove Proposition~\ref{prop:sp_trees_poly} and show that the conditions stated therein are not necessary for polynomial-time solvability of the TEXP.

\subsection{Structural Properties of  Explorations}\label{sec:struct_prop}

Let $\mathcal{G}=(V,E,T,\rho)$ be a temporal graph with source vertex~$s\in V$ and underlying graph~$G$.
If $\mathcal{G}$ is explorable, let~$J^{opt}$ be an optimal exploration that minimizes the number of edge traversals among all optimal explorations. Let~$G^{opt}$ denote its edge-induced subgraph and let~$t^{opt}$ denote its arrival time.

We say that a journey \emph{turns around} at a vertex~$v$ if it traverses an edge~$\{u,v\}$ from~$u$ to~$v$ and its next edge traversal is from~$v$ back to~$u$.
The following lemma is a modification of Lemma~1 of Aaron et al.~\cite{Aaron2014}. 

\begin{lemma}\label{lemma:aaron_lemma}
    If~$\mathcal{G}$ is explorable, then~$J^{opt}$ does not turn around at any vertex of degree two in~$G^{opt}$.
\end{lemma}
\begin{proof}
    Suppose that~$J^{opt}$ turns around at a vertex~$v$ of degree two in~$G^{opt}$ by traversing an edge~$\{u,v\}$ from~$u$ to~$v$ at time~$t_1$ and back from~$v$ to~$u$ at time~$t_2>t_1$, without traversing any other edges in between.
    Since~$v$ has degree two in~$G^{opt}$, $J^{opt}$ also traverses another edge incident to~$v$ and, hence, visits~$v$ independently of these two traversals. Thus, replacing the two traversals by waiting at~$u$ from time~$t_1$ until time~$t_2+1$ yields an exploration with no later arrival time and fewer edge traversals, contradicting the choice of~$J^{opt}$.
\end{proof}

\noindent
The following lemma justifies restricting our attention to feasible omitted patterns.

\begin{lemma}\label{lemma:opt_chain_cut_pattern}
    For every exploration~$J'$ of~$\mathcal G$, its omitted pattern~$P(J')$ belongs to~$\mathcal P$. In particular, if $\mathcal G$ is explorable, then $P^{opt}\coloneqq P(J^{opt})\in\mathcal P$.
\end{lemma}
\begin{proof}
    The edge-induced subgraph of $J'$ is a connected spanning subgraph of~$G$. Since $G-P(J')$ contains this subgraph, it is also connected. Hence, $P(J')\in\mathcal P$ by Definition~\ref{def:p}.
\end{proof}

For each feasible omitted pattern, we adapt the decomposition into chains to the graph obtained by removing the omitted edges.

\begin{definition}
    For any feasible omitted pattern~$P\in\mathcal P$, let~$G_P\coloneqq G-P$ be the spanning subgraph of~$G$ obtained by removing the edges in~$P$, and let $B_P\coloneqq B\cup\{v:\{u,v\}\in P\text{ for some }u\}$.

    The $B_P$-chains of~$G_P$ are defined analogously to the $B$-chains of~$G$, with~$G$ and~$B$ replaced by~$G_P$ and~$B_P$, respectively. A $B_P$-chain is called \emph{nontrivial} if it contains at least one internal vertex. We let $\mathcal B_P$ denote the set of nontrivial $B_P$-chains of~$G_P$.
\end{definition}

Since every vertex outside~$B_P$ has degree two in~$G_P$ and $G_P$ is connected, the edges of~$G_P$ uniquely decompose into $B_P$-chains, and distinct $B_P$-chains have disjoint sets of internal vertices.
We next establish a structural property of the final vertex of an exploration.

\begin{lemma}\label{lemma:end_in_B_P}
    For every exploration~$J$ of~$\mathcal G$, its final vertex belongs to~$B_{P(J)}$.
\end{lemma}
\begin{proof}
    Let~$v$ be the final vertex of~$J$.
    Since $B\subseteq B_{P(J)}$ by definition, we may assume that $v\notin B$ and, hence, $\deg_G(v)=2$. Since explorations terminate immediately upon visiting the last previously unvisited vertex, $v$ is visited for the first time by the last edge traversal of~$J$. Thus, the incident edge~$e$ of~$v$ other than the one traversed last by~$J$ is never traversed by~$J$. As $v\notin B$, the edge~$e$ belongs to a nontrivial $B$-chain with internal vertex~$v$. Consequently, $e\in P(J)$ and, hence, $v\in B_{P(J)}$.
\end{proof}

\begin{definition}
    A journey performs a \emph{complete monotone traversal} of a $B_P$-chain if it contains a sequence of consecutive edge traversals that starts at an endpoint of the chain and consists of exactly one traversal of each edge of the chain. 
    Waiting at internal vertices is allowed.
\end{definition}

\noindent
Note that every traversal of a single-edge $B_P$-chain is a complete monotone traversal.
The following lemma shows that, to ensure that all vertices of~$G$ are visited, it suffices to visit every vertex in~$B_P$ and perform a complete monotone traversal of every nontrivial $B_P$-chain.

\begin{lemma}\label{lemma:compl_traversals}
    Let $P\in\mathcal P$ and let~$J$ be a journey in~$\mathcal G$ that starts at~$s$ and visits its final vertex for the first time by its last edge traversal.
    If~$J$ performs at least one complete monotone traversal of every nontrivial $B_P$-chain and visits every vertex in~$B_P$, then~$J$ is an exploration.
\end{lemma}
\begin{proof}
    Every vertex of~$G$ either belongs to~$B_P$ or is an internal vertex of a nontrivial $B_P$-chain. Thus, by assumption, $J$ visits every vertex of~$G$ and, hence, is an exploration.
\end{proof}

The following lemma shows that~$J^{opt}$ not only satisfies the sufficient conditions of Lemma~\ref{lemma:compl_traversals} for its omitted pattern but also consists entirely of complete monotone traversals.

\begin{lemma}\label{lemma:sufficient_compl_traversals}
    If $\mathcal G$ is explorable, then $J^{opt}$ consists entirely of complete monotone traversals of $B_{P^{opt}}$-chains.
\end{lemma}
\begin{proof}
    By Lemma~\ref{lemma:opt_chain_cut_pattern}, $P^{opt}\in\mathcal P$. By definition of~$P^{opt}$, $J^{opt}$ uses only edges of~$G_{P^{opt}}$.
    Every internal vertex~$v$ of a $B_{P^{opt}}$-chain has degree two in~$G$, and both its incident edges are nontrivial chain edges not contained in~$P^{opt}$. Thus, both edges are traversed by~$J^{opt}$ and, hence, $\deg_{G^{opt}}(v)=2$.
    By Lemma~\ref{lemma:aaron_lemma}, $J^{opt}$ does not turn around at any such vertex. Since~$J^{opt}$ starts at $s\in B\subseteq B_{P^{opt}}$ and, by Lemma~\ref{lemma:end_in_B_P}, ends at a vertex in~$B_{P^{opt}}$, it follows that~$J^{opt}$ consists entirely of complete monotone traversals of $B_{P^{opt}}$-chains.
\end{proof}

\begin{definition}\label{def:foremost}
    For a feasible omitted pattern~$P\in\mathcal P$, an exploration~$J$ of~$\mathcal G$ is called a \emph{foremost exploration with respect to~$P$} if it consists entirely of complete monotone traversals of $B_P$-chains and has minimum arrival time among all such explorations.
\end{definition}

If $\mathcal G$ is explorable, then, by Lemma~\ref{lemma:sufficient_compl_traversals}, $J^{opt}$ is a foremost exploration with respect to~$P^{opt}$.
Thus, to solve the TEXP, it suffices to compute, for every feasible omitted pattern~$P\in\mathcal P$, a foremost exploration with respect to~$P$, if one exists. By Lemma~\ref{lemma:compl_traversals}, when computing such an exploration, it suffices to keep track of visits to vertices in~$B_P$ and complete monotone traversals of nontrivial $B_P$-chains. The following lemma shows that the total number of these
requirements can be bounded in terms of~$b$ and~$\beta$.

\begin{lemma}\label{lemma:requirements_bound}
    For every feasible omitted pattern~$P\in\mathcal P$, we have $|B_P|\le b+2\beta$ and $|\mathcal B_P|\le 2\beta$, and, hence, $|B_P|+|\mathcal B_P|\le b+4\beta$.
\end{lemma}
\begin{proof}
    Recall that $b=|B|$ and $\beta=|\mathcal B|$. Let $r\coloneqq|P|$. Since~$P$ is a feasible omitted pattern, it contains at most one edge from each nontrivial $B$-chain and, hence, $r\le\beta$.
    Each edge in~$P$ contributes at most two additional vertices to~$B_P$, so $|B_P|\le b+2r\le b+2\beta$.
    Every $B$-chain of~$G$ not containing an edge in~$P$ is also a $B_P$-chain of~$G_P$, whereas removing an edge from a nontrivial $B$-chain yields at most two $B_P$-chains of~$G_P$. Thus,
    \[
    |\mathcal B_P|\le (\beta-r)+2r=\beta+r\le 2\beta.
    \]
    Combining the two bounds yields $|B_P|+|\mathcal B_P|\le b+4\beta$.
\end{proof}

\subsection{An Algorithm Based on Foremost Temporal Paths}\label{sec:algo}

In this section, we present an algorithm that solves the TEXP. Let $\mathcal G=(V,E,T,\rho)$ be a temporal graph with given source vertex~$s\in V$ and underlying graph~$G$. For each feasible omitted pattern~$P\in\mathcal P$, we compute a foremost exploration with respect to~$P$, if one exists. To this end, we construct an auxiliary temporal graph and apply the single-source foremost-path algorithm of Wu et al.~\cite[Algorithm~1]{Wu2016}.

We first describe the temporal graph representation and the algorithm of Wu et al.~\cite{Wu2016}, then present our algorithm for the TEXP, and finally prove its correctness and analyze its runtime.

In the temporal graph representation used by Wu et al.~\cite{Wu2016}, a directed temporal graph is given by $D=(V_D,E_D)$, where $V_D$ is the set of vertices and each temporal edge~$e\in E_D$ is a quadruple $e=(u,v,t,\lambda)$ representing a traversal from vertex~$u$ to vertex~$v$ with starting time~$t$ and arrival time~$t+\lambda$, where $\lambda>0$. A \emph{temporal path} in~$D$ is a sequence of temporal edges in which the end vertex of each edge is the start vertex of the next edge and the starting time of each edge after the first is no earlier than the arrival time of the preceding edge. Hence, waiting at vertices is allowed. A \emph{foremost temporal path} from vertex~$u$ to vertex~$v$ in~$D$ is a temporal path with minimum arrival time among all temporal paths from~$u$ to~$v$ in~$D$.
The single-source foremost-path algorithm of Wu et al.~\cite[Algorithm~1]{Wu2016} takes as input a temporal graph~$D=(V_D,E_D)$ represented by a list of its temporal edges in nondecreasing order of their starting times, a source vertex~$x\in V_D$, and a time interval $[t_\alpha,t_\omega]$. The algorithm computes the earliest arrival time at every vertex~$v\in V_D$ when starting at~$x$ at time~$t_\alpha$. If no temporal path from~$x$ to~$v$ exists within the given time interval, the algorithm assigns~$+\infty$ to~$v$. As noted by Wu et al.~\cite{Wu2016}, the algorithm can be straightforwardly extended to also return a corresponding foremost temporal path for each reachable vertex.

We now describe the construction of the auxiliary temporal graph $D_P=(V_P,E_P)$ for a given feasible omitted pattern~$P\in\mathcal P$. The construction allows us to obtain a foremost exploration of~$\mathcal G$ with respect to~$P$, if one exists, from a foremost temporal path in~$D_P$.

\stepparagraph{Precomputation} For a fixed feasible omitted pattern~$P\in\mathcal P$, we first precompute traversal times for both orientations of every $B_P$-chain. Each $B_P$-chain~$\pi$ has two orientations, corresponding to its two possible directions of traversal. We denote either orientation by~$\vec\pi$ and call it an \emph{oriented $B_P$-chain}.

For an orientation $\vec\pi=(v_0,v_1,\ldots,v_\ell)$ of a $B_P$-chain~$\pi$ and a time step~$t\in\{0,\dots,T-1\}$ with $\rho(\{v_0,v_1\},t)=1$, let $A_{\vec\pi}(t)$ denote the earliest possible arrival time at~$v_\ell$ when performing a complete monotone traversal of~$\pi$ in the orientation~$\vec\pi$, starting with the traversal of the first edge~$\{v_0,v_1\}$ at time~$t$. We set $A_{\vec\pi}(t)=+\infty$ if such a traversal cannot be completed within the lifetime of~$\mathcal G$.

To compute these values, we first precompute, for every edge~$e$ of~$G_P$ and every time step~$t\in\{0,\dots,T\}$, the earliest time at or after~$t$ at which~$e$ is available, storing~$+\infty$ if no such time exists. Then, for each oriented $B_P$-chain~$\vec\pi$ and each time step~$t\in\{0,\dots,T-1\}$ at which its first edge is available, we compute $A_{\vec\pi}(t)$ by traversing the first edge at time~$t$ and greedily traversing the remaining edges in their prescribed order, using the precomputed availability times. Since waiting is allowed, arriving earlier at an internal vertex cannot be disadvantageous for traversing the remaining edges. Thus, this greedy procedure yields the earliest possible arrival time, or determines that the traversal cannot be completed within the lifetime of~$\mathcal G$.

\stepparagraph{Construction of the auxiliary temporal graph} We define the set of requirements $\mathcal Q_P\coloneqq B_P\mathbin{\dot\cup}\mathcal B_P$, for which $q\coloneqq|\mathcal Q_P|\leq b+4\beta$ holds by Lemma~\ref{lemma:requirements_bound}. A requirement in~$B_P$ is satisfied by visiting the corresponding vertex, whereas a requirement in~$\mathcal B_P$ is satisfied by performing a complete monotone traversal of the corresponding chain.
We construct an auxiliary temporal graph~$D_P=(V_P,E_P)$ with vertex set
\[
V_P\coloneqq\{(x,S):x\in B_P,\ S\subseteq\mathcal Q_P\}.
\]
A vertex $(x,S)$ represents being at vertex~$x$ of~$G_P$ after satisfying precisely the requirements in~$S$. Accordingly, we choose $(s,\{s\})$ as the source vertex of~$D_P$.
For every oriented $B_P$-chain $\vec\pi=(v_0,v_1,\ldots,v_\ell)$ and every subset $S\subseteq\mathcal Q_P$, let
\[
S'\coloneqq S\cup\{v_\ell\}\cup\bigl(\{\pi\}\cap\mathcal B_P\bigr)
\]
be the set of requirements satisfied after a complete monotone traversal of~$\pi$ in the orientation~$\vec\pi$, given that precisely the requirements in~$S$ were satisfied before the traversal.
For every time step~$t\in\{0,\dots,T-1\}$ with $\rho(\{v_0,v_1\},t)=1$ and $A_{\vec\pi}(t)<+\infty$, we introduce the temporal edge
\[
e_{\vec\pi,S,t}=\bigl((v_0,S),(v_\ell,S'),t,A_{\vec\pi}(t)-t\bigr)
\]
in~$D_P$, unless $S'=\mathcal Q_P$ and $v_\ell\in S$. Traversing this temporal edge corresponds to performing a complete monotone traversal of~$\pi$ in the orientation~$\vec\pi$ with starting time~$t$ and arrival time~$A_{\vec\pi}(t)$. The updated requirement set~$S'$ records that~$v_\ell$ has been visited and, if~$\pi$ is nontrivial, that a complete monotone traversal of~$\pi$ has been performed. For each temporal edge of~$D_P$, we store an arbitrary oriented $B_P$-chain that induces it. 
Note that every temporal edge has positive traversal time, since $A_{\vec\pi}(t)\geq t+1$.

By construction, on every temporal path in~$D_P$ starting at~$(s,\{s\})$, the second component~$S$ of each vertex~$(x,S)$ records precisely the requirements satisfied by the corresponding journey in~$\mathcal G$ up to that point. The condition excluding temporal edges with $S'=\mathcal Q_P$ and $v_\ell\in S$ ensures that every journey corresponding to a temporal path from~$(s,\{s\})$ to a vertex~$(x,\mathcal Q_P)$ visits its final vertex for the first time by its last edge traversal.

\stepparagraph{Computing a foremost exploration
with respect to $\mathbf{P}$} After performing the precomputation step and constructing the auxiliary temporal graph~$D_P=(V_P,E_P)$ for a feasible omitted pattern~$P\in\mathcal P$, we apply the single-source foremost-path algorithm of Wu et al.~\cite[Algorithm~1]{Wu2016} to~$D_P$ with source vertex~$(s,\{s\})$ and time interval~$[0,T]$. Let $d(x,S)$ denote the earliest arrival time returned by the algorithm for vertex~$(x,S)\in V_P$.

By the construction of~$D_P$, every temporal path from~$(s,\{s\})$ to a vertex~$(x,\mathcal Q_P)$ corresponds to a journey in~$\mathcal G$ that starts at~$s$, visits its final vertex for the first time by its last edge traversal, performs at least one complete monotone traversal of every nontrivial $B_P$-chain, and visits every vertex in~$B_P$. Hence, by Lemma~\ref{lemma:compl_traversals}, the corresponding journey is an exploration of~$\mathcal G$ with the same arrival time. Moreover, by construction, this exploration consists entirely of complete monotone traversals of $B_P$-chains. Let
\[
t_P\coloneqq\min_{x\in B_P}d(x,\mathcal Q_P).
\]
If $t_P<+\infty$, a foremost temporal path in~$D_P$ from~$(s,\{s\})$ to a vertex~$(x,\mathcal Q_P)$ attaining this minimum yields an exploration of~$\mathcal G$ with arrival time~$t_P$. In the correctness proof below, we show that this exploration is a foremost exploration with respect to~$P$ and that no foremost exploration with respect to~$P$ exists if $t_P=+\infty$.

As discussed above, the algorithm of Wu et al.~\cite{Wu2016} can be extended to store the predecessor edge of each vertex whenever its earliest arrival time is improved. Using the resulting predecessor array, we can reconstruct a foremost temporal path to any reachable vertex of~$D_P$. The corresponding journey in~$\mathcal G$ is obtained by replacing each temporal edge of this path with a complete monotone traversal of the associated oriented $B_P$-chain, traversing its first edge at the starting time of the temporal edge and greedily traversing its remaining edges using the precomputed availability times.

\stepparagraph{Computing an optimal exploration} We perform the procedure described above for every feasible omitted pattern~$P\in\mathcal P$, keeping track of the smallest arrival time found so far and reconstructing the corresponding exploration whenever this arrival time improves. Let
\[
t^*\coloneqq\min_{P\in\mathcal P}t_P.
\]
If $t^*=+\infty$, the algorithm reports that~$\mathcal G$ is not explorable. Otherwise, it returns~$t^*$ and the corresponding reconstructed exploration. We prove below that this exploration is optimal.

Algorithm~\ref{alg:1} shows the pseudocode of our algorithm. We denote the extended single-source foremost-path algorithm of Wu et al.~\cite{Wu2016}, which returns both the earliest arrival times and a predecessor array~$\text{pred}$, by~$\textsc{WuForemost}$. Moreover, we denote by~$\textsc{Reconstruct}$ the function that reconstructs an exploration of~$\mathcal G$ from the predecessor array and a reachable vertex~$(x,\mathcal Q_P)$ of~$D_P$ as described above.

\begin{algorithm}[htpb]
\caption{Solving the TEXP}
\label{alg:1}
\begin{algorithmic}[1]
\AlgInput A temporal graph $\mathcal G=(V,E,T,\rho)$ with connected underlying graph and a source vertex $s\in V$
\AlgOutput An optimal exploration of $\mathcal G$ and its arrival time, or a report that~$\mathcal G$ is not explorable
\State Construct the underlying graph $G$ of $\mathcal{G}$ \label{alg:texp:underlying}
\State Compute the set $\mathcal P$ of all feasible omitted patterns \label{alg:texp:patterns}
\State $t^*\gets +\infty$; $J^*\gets \emptyset$
\For{each $P\in\mathcal P$}\label{alg:texp:loop}
    \State $G_P\gets G-P$
    \State Compute $B_P$, all $B_P$-chains, $\mathcal B_P$, and $\mathcal Q_P$
    \State Precompute the earliest availability times of all edges of~$G_P$ \label{alg:texp:availability}
    \State Compute $A_{\vec\pi}(t)$ for every oriented $B_P$-chain $\vec\pi$ and every time step $t$ at which its first edge is available \label{alg:texp:traversals}
    \State Construct the auxiliary temporal graph~$D_P$ \label{alg:texp:auxiliary}
    \State $(d,\mathrm{pred})\gets\textsc{WuForemost}(D_P,(s,\{s\}),[0,T])$ \label{alg:texp:foremost}
    \State Choose $x_P\in\arg\min_{x\in B_P}d(x,\mathcal Q_P)$ \label{alg:texp:select}
    \State $t_P\gets d(x_P,\mathcal Q_P)$
    \If{$t_P<t^*$}
        \State $t^*\gets t_P$
        \State $J^*\gets\textsc{Reconstruct}((x_P,\mathcal Q_P), \mathrm{pred})$ \label{alg:texp:reconstruct}
    \EndIf
\EndFor
\If{$t^*= +\infty$}\label{alg:start-last-loop}
    \State \Return ``$\mathcal{G}$ is not explorable''
\EndIf
\State \Return $t^*, J^*$\label{alg:return}
\end{algorithmic}
\end{algorithm}

\begin{theorem}
    Given a temporal graph $\mathcal{G} = (V,E,T,\rho)$ with source vertex~$s\in V$, Algorithm~\ref{alg:1} correctly solves the Temporal Exploration Problem.
\end{theorem}
\begin{proof}
For every feasible omitted pattern~$P\in\mathcal P$, let $t_P\coloneqq\min_{x\in B_P}d(x,\mathcal Q_P)$. We first show that $t_P<+\infty$ if and only if a foremost exploration with respect to~$P$ exists, and that, in this case, $t_P$ is its arrival time.

Consider any feasible omitted pattern~$P\in\mathcal P$ with $t_P<+\infty$. Let~$F_P$ be a foremost temporal path in~$D_P$ from~$(s,\{s\})$ to~$(x,\mathcal Q_P)$ for some $x\in B_P$ with arrival time~$t_P$, corresponding to a sequence of oriented $B_P$-chains $(\vec\pi_1,\ldots,\vec\pi_h)$.

For each $i\in\{1,\ldots,h\}$, let~$\sigma_i$ denote the starting time of the temporal edge of~$F_P$ corresponding to~$\vec\pi_i$, and let $\tau_i\coloneqq A_{\vec\pi_i}(\sigma_i)$ be its arrival time. Setting $\tau_0\coloneqq 0$, we have $\sigma_i\geq\tau_{i-1}$ for every $i\in\{1,\ldots,h\}$ since~$F_P$ is a temporal path. By the construction of~$D_P$, a complete monotone traversal of~$\pi_i$ in the orientation~$\vec\pi_i$ starting at time~$\sigma_i$ and ending at time~$\tau_i$ exists for every $i\in\{1,\ldots,h\}$. Since waiting is allowed, these traversals can be concatenated into a journey~$J_P$ in~$\mathcal G$ starting at~$s$.

Since~$F_P$ ends at~$(x,\mathcal Q_P)$, every requirement is satisfied, that is, $J_P$ visits every vertex in~$B_P$ and performs at least one complete monotone traversal of every nontrivial $B_P$-chain. Moreover, by the construction of~$D_P$, the last temporal edge of~$F_P$ corresponds to a complete monotone traversal ending at a previously unvisited vertex of~$B_P$. Thus, $J_P$ visits its final vertex for the first time by its last edge traversal. By Lemma~\ref{lemma:compl_traversals}, $J_P$ is an exploration of~$\mathcal G$ with arrival time $\tau_h=t_P$. Moreover, by construction, $J_P$ consists entirely of complete monotone traversals of $B_P$-chains.

Conversely, consider any feasible omitted pattern~$P\in\mathcal P$ and any exploration~$J'$ of~$\mathcal G$ that consists entirely of complete monotone traversals of $B_P$-chains. Let $(\vec\pi_1,\ldots,\vec\pi_h)$ be the corresponding sequence of oriented $B_P$-chains. For each $i\in\{1,\ldots,h\}$, let~$x_i$ denote the final vertex of~$\vec\pi_i$, let~$\sigma_i$ and~$\tau_i$ denote the starting and arrival times of the corresponding complete monotone traversal in~$J'$, respectively, and let~$S_i$ denote the set of requirements satisfied by~$J'$ upon completing this traversal. We set $x_0\coloneqq s$ and $S_0\coloneqq\{s\}$.

Since~$J'$ consists entirely of complete monotone traversals of $B_P$-chains, the sets of satisfied requirements obey $S_i=S_{i-1}\cup\{x_i\}\cup\bigl(\{\pi_i\}\cap\mathcal B_P\bigr)$ for every $i\in\{1,\ldots,h\}$. Since~$J'$ is an exploration, it visits every vertex in~$B_P$ and, by its structure, performs at least one complete monotone traversal of every nontrivial $B_P$-chain. Hence, $S_h=\mathcal Q_P$. Moreover, since~$J'$ visits its final vertex~$x_h\in B_P$ for the first time by its last edge traversal, we have $S_i\neq\mathcal Q_P$ for every $i\in\{0,\ldots,h-1\}$ and $x_h\notin S_{h-1}$. Thus, there is no index $i\in\{1,\ldots,h\}$ for which both $S_i=\mathcal Q_P$ and $x_i\in S_{i-1}$ hold, so the condition for excluding temporal edges in the construction of~$D_P$ does not apply to any of the complete monotone traversals of~$J'$.

Since~$J'$ performs a complete monotone traversal of~$\pi_i$ in the orientation~$\vec\pi_i$ starting at time~$\sigma_i$ and arriving at time~$\tau_i$, we have $A_{\vec\pi_i}(\sigma_i)\leq\tau_i$ for every $i\in\{1,\ldots,h\}$. Consequently, by construction, $D_P$ contains the temporal edge
\[
\bigl((x_{i-1},S_{i-1}),(x_i,S_i),\sigma_i,A_{\vec\pi_i}(\sigma_i)-\sigma_i\bigr)
\]
for every $i\in\{1,\ldots,h\}$. Moreover, since $A_{\vec\pi_i}(\sigma_i)\leq\tau_i\leq\sigma_{i+1}$ for every $i\in\{1,\ldots,h-1\}$, these temporal edges form a temporal path in~$D_P$ from~$(s,\{s\})$ to~$(x_h,\mathcal Q_P)$ with arrival time $A_{\vec\pi_h}(\sigma_h)\leq\tau_h$. Consequently, $t_P\leq\tau_h$, where~$\tau_h$ is the arrival time of~$J'$.

Combining both directions, we conclude that, for every feasible omitted pattern~$P\in\mathcal P$, a foremost exploration with respect to~$P$ exists if and only if $t_P<+\infty$. In this case, the exploration~$J_P$ reconstructed from a foremost temporal path attaining~$t_P$ is a foremost exploration with respect to~$P$ according to Definition~\ref{def:foremost}.

It remains to show that Algorithm~\ref{alg:1} correctly solves the TEXP. Suppose first that~$\mathcal G$ is explorable. By Lemma~\ref{lemma:opt_chain_cut_pattern}, $P^{opt}\in\mathcal P$, and by Lemma~\ref{lemma:sufficient_compl_traversals}, $J^{opt}$ consists entirely of complete monotone traversals of $B_{P^{opt}}$-chains. Hence, $t_{P^{opt}}\leq t^{opt}$. Moreover, since every finite value~$t_P$ corresponds to an exploration of~$\mathcal G$, we have $t^{opt}\leq t_P$ for every $P\in\mathcal P$. Consequently,
\[
t^*=\min_{P\in\mathcal P}t_P=t^{opt}.
\]
Thus, the algorithm returns an optimal exploration of~$\mathcal G$ together with its arrival time.

If, on the other hand, $\mathcal G$ is not explorable, then $t_P=+\infty$ for every $P\in\mathcal P$, since every finite value~$t_P$ corresponds to an exploration of~$\mathcal G$. Hence, $t^*=+\infty$, and the algorithm correctly reports that~$\mathcal G$ is not explorable.
\end{proof}

Having established the correctness of Algorithm~\ref{alg:1}, we now analyze its runtime to prove our main result, Theorem~\ref{thm:chain_cut}, which we restate here for convenience.

\mainthm*
\begin{proof}
We show that Algorithm~\ref{alg:1} runs in the stated time. Recall that $n=|V|$ and $m=|E|$.

In line~\ref{alg:texp:underlying}, we construct the underlying graph~$G$ of~$\mathcal G$ in an adjacency-matrix representation, which takes $O(n^2\cdot T)$ time.

To compute all feasible omitted patterns in line~\ref{alg:texp:patterns}, we first construct a compressed multigraph with vertex set~$B$ from~$G$ by replacing each nontrivial $B$-chain~$\pi_i$ by a single edge~$e_i$ between its endpoints (a loop if the chain is closed) and retaining all single-edge $B$-chains. Computing the $B$-chains and constructing this multigraph takes $O(n^2)$ time.

Recall that a feasible omitted pattern contains at most one edge from each nontrivial $B$-chain. Consider a subset $I\subseteq\{1,\ldots,\beta\}$ and an omitted pattern~$P$ obtained by choosing exactly one edge from each chain~$\pi_i$ with $i\in I$ and no other edges. Since each remaining portion of a $B$-chain containing an omitted edge is attached to one of its original endpoints, $G-P$ is connected if and only if the compressed multigraph obtained by removing the edges~$e_i$ for all $i\in I$ is connected. Thus, the feasibility of~$P$ depends only on~$I$ and not on the choice of omitted edges within the corresponding chains.

For each of the $2^\beta$ subsets $I\subseteq\{1,\ldots,\beta\}$, we perform this connectivity test in $O(n^2)$ time. For every subset passing the test, we enumerate the $\prod_{i\in I}|E(\pi_i)|$ omitted patterns obtained by choosing one edge from each corresponding nontrivial $B$-chain, where the empty product equals~$1$ and corresponds to the empty omitted pattern. This generates every feasible omitted pattern exactly once. Representing each feasible omitted pattern as a list of its omitted edges, generating one pattern takes $O(\beta+1)$ time. Hence, all~$p$ feasible omitted patterns can be computed in $O(n^2+2^\beta\cdot n^2+p\cdot(\beta+1))$ time.

The initialization of~$t^*$ and~$J^*$ takes constant time.

We next analyze one iteration of the loop over all feasible omitted patterns starting in line~\ref{alg:texp:loop}. For a fixed feasible omitted pattern~$P\in\mathcal P$, obtaining~$G_P=G-P$ in its adjacency-matrix representation takes $O(n^2)$ time. The set~$B_P$, all $B_P$-chains, $\mathcal B_P$, and~$\mathcal Q_P$ can then also be computed in $O(n^2)$ time.

In lines~\ref{alg:texp:availability}--\ref{alg:texp:traversals}, we precompute the information required for constructing the auxiliary temporal graph~$D_P$. For every edge~$e$ of~$G_P$ and every time step~$t\in\{0,\dots,T\}$, we compute the earliest time at or after~$t$ at which~$e$ is available, storing $+\infty$ if no such time exists. This can be done by processing the time steps in reverse order, taking $O(m\cdot T)$ time in total.

For every oriented $B_P$-chain~$\vec\pi$ and every time step~$t\in\{0,\dots,T-1\}$ at which its first edge is available, we then compute $A_{\vec\pi}(t)$ by greedily traversing the edges of the oriented chain using the precomputed availability times. Each such computation takes $O(|E(\pi)|)$ time. Since the $B_P$-chains are edge-disjoint and each of them has two orientations, the total number of edges across all oriented chains is at most~$2m$. Thus, computing all values~$A_{\vec\pi}(t)$ also takes $O(m\cdot T)$ time.

Next, we construct the auxiliary temporal graph~$D_P$ in line~\ref{alg:texp:auxiliary}. Recall that $q=|\mathcal Q_P|\leq b+4\beta$ by Lemma~\ref{lemma:requirements_bound}. The graph~$D_P$ contains $|V_P|=|B_P|\cdot 2^q$ vertices. Representing every subset of requirements as a binary vector of length~$q$, we can generate and index all vertices of~$D_P$ in $O(q\cdot|B_P|\cdot 2^q)$ time. Since there are at most~$m$ $B_P$-chains, each of which has two orientations, and each orientation induces at most~$T$ temporal edges for every subset of requirements, we have $|E_P|\leq 2m\cdot T\cdot 2^q$.

The algorithm of Wu et al.~\cite{Wu2016} requires the temporal edges to be given in nondecreasing order of their starting times. To generate the temporal edges of~$D_P$ directly in this order, we process the time steps~$t\in\{0,\dots,T-1\}$ in increasing order. For each time step~$t$, we consider every oriented $B_P$-chain~$\vec\pi$ whose first edge is available at time~$t$ and for which $A_{\vec\pi}(t)<+\infty$. For each subset $S\subseteq\mathcal Q_P$, we generate the corresponding temporal edge unless $S'=\mathcal Q_P$ and $v_\ell\in S$. Computing the updated requirement set~$S'$, checking this additional condition, and determining the indices of the endpoints of the temporal edge take $O(q)$ time. We also store a reference to the oriented chain inducing the temporal edge. Hence, generating all temporal edges of~$D_P$ takes $O(q\cdot m\cdot T\cdot 2^q)$ time. Since~$G$ is connected and has at least two vertices, we have $|B_P|\leq n\leq 2m$. Consequently, constructing the entire auxiliary temporal graph~$D_P$ takes $O(q\cdot m\cdot T\cdot 2^q)$ time.

By Theorem~1 of Wu et al.~\cite{Wu2016}, the single-source foremost-path algorithm applied in line~\ref{alg:texp:foremost} runs in $O(|V_P|+|E_P|)=O(|B_P|\cdot 2^q+m\cdot T\cdot 2^q)$ time. Recording the predecessor edge whenever an arrival time is improved takes constant additional time per update and does not increase this runtime bound.

After obtaining the earliest arrival times~$d(x,S)$, choosing $x_P\in\arg\min_{x\in B_P}d(x,\mathcal Q_P)$ in line~\ref{alg:texp:select} takes $O(|B_P|)$ time. Computing~$t_P$, comparing it with~$t^*$, and updating~$t^*$ if necessary take constant time. If the smallest arrival time found so far is improved, we reconstruct the corresponding exploration in line~\ref{alg:texp:reconstruct} by following the stored predecessor edges and replacing each temporal edge of the auxiliary temporal graph by the associated complete monotone traversal. Since every edge traversal in~$\mathcal G$ takes one time step and the arrival time of an exploration is at most~$T$, the reconstructed exploration consists of at most~$T$ edge traversals. Using the precomputed availability times, the reconstruction therefore takes $O(T)$ time.

Combining these bounds, the total runtime of one iteration of the loop over all feasible omitted patterns is
\[
O(n^2+q\cdot m\cdot T\cdot 2^q).
\]
Recall that $q\leq b+4\beta=O(b+\beta)$ by Lemma~\ref{lemma:requirements_bound}. Since $b=|B|\leq n$ and the nontrivial $B$-chains have pairwise disjoint, nonempty sets of internal vertices, we have $b=O(n)$ and $\beta=O(n)$ and, hence, $q=O(n)$. Using $m<n^2$, the runtime of one iteration is thus bounded by $2^{O(b+\beta)}\cdot n^3\cdot T=2^{O(b+\beta)}\cdot T\cdot n^{O(1)}$.

Algorithm~\ref{alg:1} performs one iteration of the loop for each of the~$p$ feasible omitted patterns. Finally, the check and output in lines~\ref{alg:start-last-loop}--\ref{alg:return} take~\(O(T)\) time in total.

Since $p\geq 1$ and $T\geq 1$, the runtimes of the initial and final steps are absorbed by the total runtime of the loop. Hence, the overall runtime of Algorithm~\ref{alg:1} is bounded by
\[
p\cdot 2^{O(b+\beta)}\cdot T\cdot n^{O(1)},
\]
as claimed.
\end{proof}

\subsection{Sufficient Conditions for Polynomial-Time Solvability}\label{sec:sufficient_conditions}

In this subsection, we derive sufficient conditions for polynomial-time solvability of the TEXP from the runtime bound in Theorem~\ref{thm:chain_cut} and show that the conditions conjectured by Aaron et al. are sufficient but not necessary. We first state a direct consequence of the runtime bound in terms of the parameters~$p$, $b$, and~$\beta$.

\begin{corollary}\label{cor:polynomial}
    Let~$\mathcal{C}$ be a family of connected graphs. Suppose that there exist constants~$c_1,c_2,c_3>0$, depending only on~$\mathcal C$, such that, for every $n$-vertex graph~$G\in\mathcal{C}$ and every source vertex~$s\in V(G)$, we have~$p\leq c_1\cdot n^{c_2}$ and~$b+\beta\leq c_3\cdot \log(n)$. Then, the TEXP is polynomial-time solvable for temporal graphs whose underlying graphs belong to~$\mathcal{C}$.
\end{corollary}
\begin{proof}
    Under the stated assumptions, Theorem~\ref{thm:chain_cut} yields a runtime of $c_1\cdot n^{c_2}\cdot 2^{O(c_3\cdot \log(n))}\cdot T\cdot n^{O(1)}=T\cdot n^{O(1)}$. Since the lifetime~$T$ is bounded by the input size, this runtime is polynomial in the input size.
\end{proof}

To relate the conditions of Corollary~\ref{cor:polynomial} to those conjectured by Aaron et al.~\cite{Aaron2014}, we first establish an upper bound on the number of feasible omitted patterns in terms of the number of spanning trees of the underlying graph and the number of nontrivial $B$-chains.

\begin{lemma}\label{lemma:spanning_trees}
    Let $\mathcal{G}=(V,E,T,\rho)$ be a temporal graph with source vertex~$s\in V$ and let~$\operatorname{ST}_G$ be the set of spanning trees of the underlying graph~$G$ with $\operatorname{st}_G\coloneqq|\operatorname{ST}_G|$. Then, $p\leq\operatorname{st}_G\cdot 2^\beta$.
\end{lemma}
\begin{proof}
    Recall that $E(\mathcal B)$ denotes the set of all nontrivial chain edges of~$G$. For every spanning tree~$R\in\operatorname{ST}_G$, let~$E(R)$ denote the set of edges of~$R$ and let $\mathcal H_R\coloneqq E(\mathcal B)\setminus E(R)$. We first show that the set~$\mathcal P$ of all feasible omitted patterns satisfies $\mathcal P=\bigcup_{R\in\operatorname{ST}_G}\{H:H\subseteq\mathcal H_R\}$.

    For every spanning tree~$R\in\operatorname{ST}_G$ and every subset~$H\subseteq\mathcal H_R$, we have $H\subseteq E(\mathcal B)$, and the graph~$G-H$ contains~$R$ and is, hence, connected. Thus, $H\in\mathcal P$.

    Conversely, for every feasible omitted pattern~$P\in\mathcal P$, the graph~$G-P$ is connected and, hence, contains a spanning tree~$R$. Since every edge in~$P$ belongs to~$E(\mathcal B)$ and is absent from~$R$, we have $P\subseteq\mathcal H_R$. This establishes the claimed equality.

    A spanning tree~$R$ omits at most one edge from each nontrivial $B$-chain, since omitting two or more edges from such a chain disconnects some of its internal vertices from the rest of the graph. Hence, $|\mathcal H_R|\leq\beta$ for every $R\in\operatorname{ST}_G$. Consequently,
    \[
    p=|\mathcal P|\leq\sum_{R\in\operatorname{ST}_G}2^{|\mathcal H_R|}\leq\operatorname{st}_G\cdot 2^\beta.\qedhere
    \]
\end{proof}

We now show that the assumptions of Proposition~\ref{prop:sp_trees_poly} imply the sufficient conditions of Corollary~\ref{cor:polynomial}. To this end, we bound the parameters~$b$ and~$\beta$ in terms of the maximum number of leaves of a spanning tree of the underlying graph and use Lemma~\ref{lemma:spanning_trees} to bound~$p$.

\mainprop*
\begin{proof}
Let $\mathcal G=(V,E,T,\rho)$ be a temporal graph with underlying graph $G\in\mathcal C$ and an arbitrary source vertex~$s\in V$. Let~$l(R)$ denote the number of leaves of a spanning tree~$R$ of~$G$ and let $L\coloneqq\max_{R\in\operatorname{ST}_G}l(R)$ be the maximum number of leaves of any spanning tree of~$G$.

We first bound~$b$ in terms of~$L$. Every vertex of degree one in~$G$ is a leaf of every spanning tree of~$G$. Hence, $G$ contains at most~$L$ vertices of degree one. Let~$\ell$ denote the number of vertices of~$G$ of degree at least three. By Theorem~1 of Karpov~\cite{Karpov2014}, $G$ has a spanning tree with at least~$\ell/5$ leaves, which implies that $\ell\leq 5L$. Since~$G$ is connected and has at least two vertices, it contains no vertices of degree zero. Hence,
\[
b=|B|=|\{v\in V(G):\deg_G(v)\neq 2\}\cup\{s\}|\leq 5L+L+1=6L+1.
\]

Next, we bound the number~$\beta$ of nontrivial $B$-chains in terms of~$L$. To this end, consider an arbitrary spanning tree~$R$ of~$G$. As established in the proof of Lemma~\ref{lemma:spanning_trees}, at most one edge of each nontrivial $B$-chain is absent from~$R$. We distinguish between the nontrivial $B$-chains entirely contained in~$R$ and those with one edge absent from~$R$.

We replace each nontrivial $B$-chain entirely contained in~$R$ by a single edge between its endpoints. The edges introduced in this way form a forest on the vertex set~$B$, since any cycle formed by these edges would correspond to a cycle in~$R$. Hence, there are at most $|B|-1$ such nontrivial $B$-chains.

For every nontrivial $B$-chain with one edge absent from~$R$, at least one endpoint of the missing edge is an internal vertex of the chain. This vertex has degree two in~$G$ and degree one in~$R$ and is, hence, a leaf of~$R$. Since distinct $B$-chains have disjoint sets of internal vertices, each such chain contributes a distinct leaf of~$R$. Consequently, there are at most~$L$ such nontrivial $B$-chains. Combining both cases yields
\[
\beta\leq |B|-1+L=b-1+L\leq 7L.
\]

By assumption, $L\leq c_3\cdot\log(n)$ and $\operatorname{st}_G\leq c_1\cdot n^{c_2}$, where $c_1,c_2,c_3$ depend only on~$\mathcal C$. Consequently, $b+\beta\leq 13L+1\leq 13c_3\cdot\log(n)+1=O(\log(n))$. Moreover, by Lemma~\ref{lemma:spanning_trees},
\[
p\leq\operatorname{st}_G\cdot 2^\beta\leq c_1\cdot n^{c_2}\cdot 2^{7c_3\cdot\log(n)}=n^{O(1)}.
\]
Thus, the bounds $p=n^{O(1)}$ and $b+\beta=O(\log(n))$ hold uniformly over all $n$-vertex graphs~$G\in\mathcal C$ and all source vertices~$s\in V(G)$, with implicit constants depending only on~$\mathcal C$. Hence, by Corollary~\ref{cor:polynomial}, the TEXP is polynomial-time solvable for temporal graphs whose underlying graphs belong to~$\mathcal C$.
\end{proof}

We now show that the conditions conjectured by Aaron et al.~\cite{Aaron2014} are not necessary for polynomial-time solvability of the TEXP. To this end, we present a family of underlying graphs with superpolynomially many spanning trees that nevertheless satisfies the sufficient conditions of Corollary~\ref{cor:polynomial}.

\begin{example}\label{ex}
For every integer~$n\geq 9$, let~$k\coloneqq\lceil\log(n)\rceil$ and let~$G_n$ be the graph on~$n$ vertices consisting of a complete graph~$K_k$ on vertices~$\{v_1,\ldots,v_k\}$ and a path on~$n-k$ additional vertices~$v_{k+1},\ldots,v_n$, attached to~$v_k$, as shown in Figure~\ref{fig:clique_path}. Let~$\mathcal C\coloneqq\{G_n:n\geq 9\}$ denote the resulting family of graphs.

Since removing any edge of the attached path~$(v_k,v_{k+1},\ldots,v_n)$ disconnects~$G_n$, every spanning tree of~$G_n$ consists of a spanning tree of~$K_k$ together with all edges of the attached path. Thus, by Cayley's formula~\cite{Cayley1889} (see also~\cite[pp.~82--83]{West2001}), the number of spanning trees of~$G_n$ is $\operatorname{st}_{G_n}=k^{k-2}=n^{\Theta(\log(\log(n)))}$,
which is superpolynomial in~$n$. Nevertheless, every spanning tree of~$G_n$ has at most~$k=O(\log(n))$ leaves, since it has at most~$k-1$ leaves in~$K_k$ and at most one leaf outside~$K_k$, namely~$v_n$.

\begin{figure}[htbp]
    \centering
\begin{tikzpicture}[every node/.style={font=\small}]
    \def\rad{1.5}

    \foreach \i in {0,...,5} {
        \pgfmathsetmacro{\ang}{60*\i}
        \coordinate (c\i) at (\ang:\rad);
    }
    
    \foreach \i in {0,...,5} {
        \foreach \j in {0,...,5} {
            \ifnum\i<\j\relax
                \draw[black, thin] (c\i) -- (c\j);
            \fi
        }
    }

    \foreach \i in {0,...,5} {

        \node (N\i)[circle,draw,fill=white,inner sep=2.5pt] at (c\i) {};
    }
    
    \node[above =4pt] at (c1) {$v_1$};
    \node[above =4pt] at (c2) {$v_2$};
    \node[below =4pt] at (c3) {$\cdots$};
    \node[below =4pt] at (c5) {$v_{k-1}$};
    \node[below =4pt] at (c4) {$\cdots$};

    \node[below=5pt] at (c0) {$v_k$};

    \coordinate (p1) at (3,0);
    \coordinate (p2) at (4.2,0);
    \coordinate (plast) at (7.2,0);

    \draw (N0) -- (p1) -- (p2) -- (plast);

    \foreach \p in {p1,p2,plast} {
        \node[circle,draw,fill=white,inner sep=2.5pt]
            at (\p) {};
    }

    \node[below=5pt] at (p1) {$v_{k+1}$};
    \node[below=5pt] at (p2) {$v_{k+2}$};
    \node[below=5pt] at (plast) {$v_{n}$};

    \node[fill=white,inner sep=3pt] at (5.7,0) {$\cdots$};

\end{tikzpicture}
\caption{The underlying graph~$G_n$ from Example~\ref{ex}, consisting of a clique~$K_k$ with an attached path.}
\label{fig:clique_path}
\end{figure}
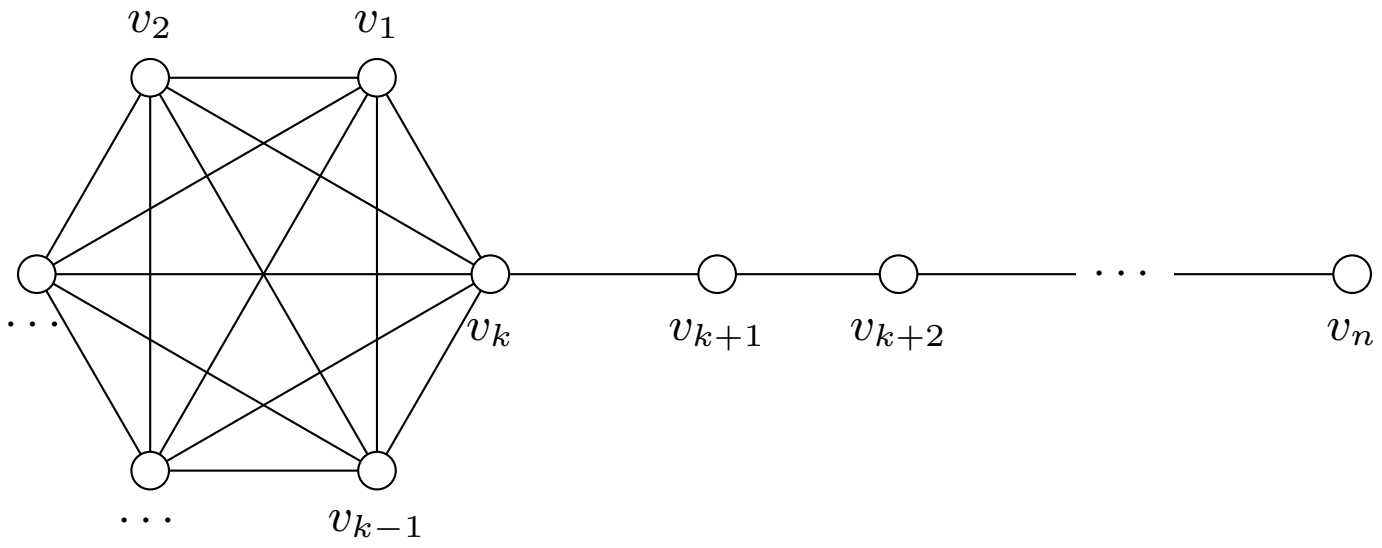

Now, consider any temporal graph~$\mathcal G$ with underlying graph~$G_n\in\mathcal C$ and an arbitrary source vertex~$s\in V(G_n)$. Since all~$k$ vertices of the clique and the endpoint~$v_n$ have degree other than two, whereas all internal vertices of the attached path have degree two, we have $b\leq k+2=O(\log(n))$, with the additional vertex accounting for~$s$ if it is an internal vertex of the attached path.

Moreover, every nontrivial $B$-chain consists exclusively of edges of the attached path, which forms a single $B$-chain unless~$s$ is one of its internal vertices, in which case it is split into two $B$-chains. Hence, $\beta\leq 2$. Finally, since all nontrivial chain edges belong to the attached path, omitting any of these edges disconnects~$G_n$. Thus, $\mathcal P=\{\emptyset\}$ and, hence, $p=1$.

Consequently, $p=1$ and $b+\beta=O(\log(n))$ hold uniformly over all graphs~$G_n\in\mathcal C$ and all choices of the source vertex~$s$, with the implicit constant depending only on~$\mathcal C$. By Corollary~\ref{cor:polynomial}, the TEXP is therefore polynomial-time solvable for temporal graphs whose underlying graphs belong to~$\mathcal C$, despite the superpolynomial number of spanning trees of these graphs.
\end{example}

Example~\ref{ex} thus disproves the maximality claim of the conjecture of Aaron et al.~\cite{Aaron2014}: the condition that the underlying graphs have polynomially many spanning trees is not necessary for polynomial-time solvability of the TEXP.

Finally, we show that the logarithmic bound on~$\beta$ in Corollary~\ref{cor:polynomial} need not be imposed separately, since a polynomial bound on~$p$ and a logarithmic bound on~$b$ together imply a logarithmic bound on~$\beta$.

\begin{proposition}
    Let~$\mathcal{C}$ be a family of connected graphs. Suppose that there exist constants~$c_1,c_2,c_3>0$, depending only on~$\mathcal C$, such that, for every $n$-vertex graph~$G\in\mathcal{C}$ and every source vertex~$s\in V(G)$, we have~$p\leq c_1\cdot n^{c_2}$ and~$b\leq c_3\cdot \log(n)$. Then, the TEXP is polynomial-time solvable for temporal graphs whose underlying graphs belong to~$\mathcal{C}$.
\end{proposition}
\begin{proof}
    Let $\mathcal G=(V,E,T,\rho)$ be a temporal graph with underlying graph~$G\in\mathcal C$ and an arbitrary source vertex~$s\in V$. Consider an arbitrary spanning tree~$R$ of~$G$, and let~$\mathcal{H}_R \coloneqq E(\mathcal{B})\setminus E(R)$, as in the proof of Lemma~\ref{lemma:spanning_trees}. As established there, every subset of~$\mathcal{H}_R$ is a feasible omitted pattern, which implies that~$p\geq 2^{|\mathcal{H}_R|}$.

    By the argument in the proof of Proposition~\ref{prop:sp_trees_poly}, at most~$b-1$ nontrivial $B$-chains are entirely contained in~$R$. Since every other nontrivial $B$-chain has exactly one edge absent from~$R$ and the $B$-chains are edge-disjoint, we have $|\mathcal H_R|\geq\beta-b+1$.

    Combining both inequalities yields $p\geq 2^{|\mathcal{H}_R|}\geq 2^{\beta-b+1}$, and, hence, 
    \[
    \beta \leq b-1 + \log(p).
    \]
    By assumption, $p\leq c_1\cdot n^{c_2}$ and $b\leq c_3\cdot\log(n)$. Consequently, $\beta\leq c_3\cdot\log(n)-1+\log(c_1\cdot n^{c_2})=O(\log(n))$.
    Thus, the bounds $p=n^{O(1)}$ and $b+\beta=O(\log(n))$ hold uniformly over all $n$-vertex graphs~$G\in\mathcal C$ and all source vertices~$s\in V(G)$, with implicit constants depending only on~$\mathcal C$. Hence, by Corollary~\ref{cor:polynomial}, the TEXP is polynomial-time solvable for temporal graphs whose underlying graphs belong to~$\mathcal C$.
\end{proof}

\section{Conclusion}
We have presented an algorithm for the TEXP with runtime $p\cdot 2^{O(b+\beta)}\cdot T\cdot n^{O(1)}$ in terms of the structural parameters~$b$, $\beta$, and~$p$. In particular, we have shown that the TEXP is polynomial-time solvable for families of underlying graphs for which $p=n^{O(1)}$ and $b=O(\log(n))$ hold uniformly over all graphs in the family and all choices of the source vertex.

The conditions conjectured by Aaron et al.~\cite{Aaron2014} imply these bounds and are, hence, sufficient for polynomial-time solvability of the TEXP. However, Example~\ref{ex} demonstrates that the condition of having polynomially many spanning trees is not necessary, thereby disproving the maximality claim of their conjecture.

A complete structural characterization of the graph classes for which the TEXP is polynomial-time solvable thus remains open. A natural direction for future work is to investigate whether the sufficient conditions on the parameters~$b$ and~$p$ can be relaxed further or whether additional structural conditions allow for polynomial-time solvability.

\bibliography{bibliography}

\end{document}